\documentclass[
aps,
prx,
amsmath,
amssymb, 
twocolumn,
superscriptaddress,
a4paper,
]{revtex4-2}

\usepackage[margin=1in]{geometry}
\usepackage{graphicx}
\usepackage{url}
\usepackage{ulem}
\usepackage{hyperref}
\hypersetup{
    colorlinks=true,
    linkcolor=blue,
    filecolor=blue,      
    urlcolor=blue,
    citecolor=blue,
}
\usepackage{lipsum}
\usepackage{mathrsfs}

\usepackage{xcolor}
\newcommand{\blue}[1]{\textcolor{blue}{#1}}

\newcommand{\papertitle}{Biophysics-informed neural network (BioPINN) for spatial mapping of tissue fluidity
}

\usepackage{lipsum}

\begin{document}

\title{\papertitle}

\author{Sahil Islam}
\affiliation{
Department of Physics, Indian Institute of Technology Hyderabad,
Telangana, India
}
\email{thesahil.islam@gmail.com}

\author{Madhurima Majumdar}
\affiliation{Department of Biomedical Engineering, Indian Institute of Technology Hyderabad, Telangana, India}
\affiliation{Department of Medical Science and Technology, Indian Institute of Technology Kharagpur, West Bengal, India}

\author{Thamarailingam Athilingam}
\affiliation{Department of Biological Sciences and Bioengineering, Indian Institute of Technology Kanpur, Uttar Pradesh, India}
\affiliation{School of Life Sciences, Gibbet Hill Campus, University of Warwick, Coventry, United Kingdom}

\author{Anupam Gupta}
\email{agupta@phy.iith.ac.in}
\affiliation{
Department of Physics, Indian Institute of Technology Hyderabad,
Telangana, India
}

\author{Mohd. Suhail Rizvi}
\email{suhailr@bme.iith.ac.in}
\affiliation{
Department of Biomedical Engineering,
Indian Institute of Technology Hyderabad,
Telangana, India
}

\begin{abstract}
Inferring the mechanical state of a tissue from its cellular configurations remains a challenge in biological physics. 
Here, we introduce BioPINN, a compact biophysics-informed neural network that distinguishes solid-like and fluid-like regions of a tissue from cell shapes.
Physical knowledge enters through the choice of input and training data: BioPINN is trained exclusively on simulated tissues far from the rigidity transition, yet it recovers the unseen phase boundary across a broad range of mechanical parameters.
Its predictions are robust to measurement noise and biological variability.
Despite being trained on passive tissues, BioPINN detects motility-driven fluidization in a simulated presomitic mesoderm explant and applied without retraining to microscopy images of the \textit{Drosophila} thorax, maps the evolving spatial pattern of fluid-like and solid-like regions during closure.
We provide a freely accessible web application at 
\url{https://thesahilgit.github.io/biopinn/} which enables users to generate spatial maps of tissue fluidity directly from microscopy images. 
These results establish a route to inferring collective tissue mechanics from routinely observable cellular structure, without requiring direct mechanical measurements.
\end{abstract}

\maketitle

\section*{Introduction}

Epithelial tissues show signatures of solid or liquid phases depending on how their cells adhere, contract and move.
This ability to modulate their emergent mechanical properties is central to development, tissue repair and disease~\cite{mongera2018fluid,hannezo2022rigidity,bi2016motility}.
These changes in tissue mechanics have been observed in several systems like zebrafish~\cite{mongera2018fluid,petridou2019fluidization,petridou2021rigidity} and \textit{Drosophila}~\cite{wang2020anisotropy} embryos, in healing wounds~\cite{tetley2019tissue}, in cultured epithelial monolayers~\cite{angelini2011glass,park2015unjamming,atia2018geometric}, and also in tumors~\cite{ilina2020cell,grosser2021cell}.
For example, during zebrafish embryo elongation, fluid like state of the posterior presomitic mesoderm allows cells to rearrange and flow, while the anterior solid-like region provides support for the stable morphology~\cite{mongera2018fluid}.
Similarly, during \textit{Drosophila} thorax closure, the two heminota must spread and remodel to fuse at the dorsal midline, and failure leaves a cleft in the adult thorax~\cite{zeitlinger1999thorax}.
During tissue repair, fluidization also enables epithelial cells to rearrange and close wounds~\cite{tetley2019tissue}.
Cultured airway epithelia unjam and flow under compression that mimics asthma~\cite{park2015unjamming}, and in breast tumors the switch from jammed to unjammed states governs how cancer cells invade~\cite{ilina2020cell}.
Thus knowing where a tissue is solid and where it is fluid is key to understanding how it builds and maintains its form.

Yet, measuring the mechanical state of a tissue remains challenging.
In vitro methods such as traction force microscopy~\cite{sabass2008high,trepat2009physical} and monolayer stress microscopy~\cite{tambe2011collective} infer forces from substrate deformations beneath cultured cells, and cannot be applied to tissues in their native environment.
In vivo measurements instead rely on injected ferrofluid or oil droplets~\cite{serwane2017vivo,mongera2018fluid}, or laser ablation, which damages the tissue~\cite{hutson2003forces}.
Cell outlines, by contrast, can be imaged routinely and non-invasively---both in vitro and in vivo~\cite{guirao2015unified}.
The shapes of these outlines are influenced by the forces acting on cells and can therefore reveal the mechanical state of the tissue~\cite{roffay2021inferring}.

This link between cell shape and tissue mechanics is also supported by theoretical studies.
In vertex models, which describe a confluent tissue as a tiling of polygonal cells \cite{nagai2001dynamic}, rigidity is lost when the tissue-averaged cell shape index ($\langle \text{Perimeter}/\sqrt{\text{Area}} \rangle$) exceeds a critical value of $\approx 3.81$~\cite{bi2015density,park2015unjamming}.
Cell geometry is thus a structural order parameter for tissue fluidity.

Real tissues, however, are heterogeneous, with cell shapes varying from cell to cell and from one region to another.
A single tissue-averaged index cannot capture the full range of cell shapes, and tissues with similar mean values may have very different shape distributions.
Moreover, measuring cell shapes from images is subject to segmentation errors, which can distort individual cells and shift the mean.
This raises the question of whether the full distribution of cell shapes provides a more reliable readout of the mechanical state of a tissue.

Machine learning can identify collective behaviour from distributions of microscopic configurations by going beyond simple averages. In physical systems, neural networks have been used to distinguish ordered and disordered phases and locate the transitions between them~\cite{carrasquilla2017machine,van2017learning}. In biological tissues, related approaches have used static images to infer cell motility and collective dynamics~\cite{braat2025shape,yang2024learning}. Identifying the mechanical state of a tissue poses a further challenge because tissue mechanics can vary across space and time. The distinction between solid-like and fluid-like states is not always clear, particularly near the rigidity transition, where relaxation is slow and fluctuations are large. In living tissues, cell-to-cell variability and measurement errors add further uncertainty to this distinction.
As a result, assigning a definite mechanical state from experimental observations can be difficult. 
However, deep inside either phase the mechanical state is clear. 
A useful classifier should therefore be able to learn from unambiguous examples alone and still identify the transition.

Here we introduce BioPINN, a biophysics-informed neural network that infers tissue mechanical state from cell shape distributions.
Trained only on simulated vertex-model tissues deep within the solid-like and fluid-like phases, it successfully recovers the rigidity transition at a target shape index of approximately 3.81~\cite{bi2015density,farhadifar2007influence}, even though no training examples from the transition region are used. 
It also generalizes to contractilities beyond its training range and remains robust to realistic measurement noise and image artifacts.
We further apply BioPINN to a simulated presomitic mesoderm explant, where it detects motility-driven fluidization, and to experimental images of \textit{Drosophila} thorax closure, where it maps the evolving spatial organization of tissue state.
Together, these results establish BioPINN as a generalizable approach for inferring tissue mechanics from microscopy images without tissue-specific retraining.
By combining biophysical principles with machine learning, this approach connects readily accessible imaging data to the underlying mechanics of living epithelial tissues.

\section*{Model}
A key challenge for any neural-network approach is the availability of well-annotated data.
Training BioPINN requires tissues of known mechanical state, but such labeled examples are difficult to obtain experimentally.
We therefore generate synthetic training data with the vertex model --- a well-established computational framework for the mechanics of confluent epithelia~\cite{nagai2001dynamic,farhadifar2007influence,bi2015density,islam2025motility,islam2026length}.
By varying cell contractility and cell--cell adhesion, the model produces tissues in both solid-like and fluid-like states, separated by a well-characterized rigidity transition~\cite{farhadifar2007influence,bi2015density}.
Biophysical knowledge enters through the choice of model and training data, as described in the following sections.

\subsection*{Vertex model and synthetic training data}

In vertex model ~\cite{farhadifar2007influence,nagai2001dynamic}, cells form a gap-free sheet of polygons connected at three-cell vertices.
The energy of a tissue containing $N_{\rm cell}$ cells is
\begin{equation}
U = \sum_{c=1}^{N_{\rm cell}} \left[ \lambda (A_c - A_0)^2 + \beta P_c^2 + \gamma P_c \right],
\label{eqn:energy}
\end{equation}
where $A_c$ and $P_c$ are the area and perimeter of cell $c$.
The first term penalises deviations from the preferred cell area $A_0$, with stiffness $\lambda$.
The remaining terms describe the cell cortex and cell--cell adhesion: $\beta$ controls perimeter contractility, while $\gamma$ represents the net line tension arising from cortical tension and adhesion.

\noindent This energy can also be written in terms of a preferred perimeter $P_0=-\gamma/2\beta$~\cite{bi2015density}, making the balance between contractility and adhesion explicit through the dimensionless target shape index
\begin{equation}
q_0 = \frac{P_0}{\sqrt{A_0}} = -\frac{\gamma}{2\beta\sqrt{A_0}} .
\label{eqn:q0}
\end{equation}
It represents the shape index a cell would attain if it could simultaneously reach its preferred area and perimeter.

\noindent At small $q_0$, cells prefer shorter perimeters than their packing allows, keeping their boundaries under tension that constrains spontaneous neighbour exchanges.
This regime includes negative $q_0$ (for $\gamma>0$), where $P_0$ is formally negative and the line tension always favors shorter junctions.
The tissue therefore behaves like a solid and resists shear.
At large $q_0$, cells can attain their preferred shapes and rearrange more freely, allowing the tissue to flow like a fluid.
For disordered tissues, Bi \textit{et al.}~\cite{bi2015density} identified the solid--fluid transition at $q_0^* \approx 3.81$.
Importantly, they showed that this transition can be inferred from cell shapes: the mean equilibrium shape factor, $\langle q \rangle$, with $q=\text{Perimeter}/\sqrt{\text{Area}}$, crosses the same threshold of approximately 3.81.

Vertices evolve through overdamped dynamics,
$\eta\,\dot{\mathbf{r}}_i = -\partial U/\partial \mathbf{r}_i$.
Cells exchange neighbours through T1 transitions when a junction shrinks below $0.1\sqrt{A_0}$.
Each simulation starts from a Voronoi tessellation of $\approx 256$ cells, with $\lambda = A_0 = \eta = 1$, and runs for $5\times10^{5}$--$10^{6}$ steps of size $2.5\times10^{-3}$.

We label tissues as fluid-like for $q_0 > 3.81$ and solid-like otherwise~\cite{bi2015density}, using the Heaviside step function
\begin{equation}
\Theta(q_0 - 3.81) =
\begin{cases}
1, & q_0 > 3.81 \quad \text{(fluid-like)},\\
0, & q_0 \le 3.81 \quad \text{(solid-like)}.
\end{cases}
\label{eqn:theta}
\end{equation}

Near the rigidity transition, relaxation slows and the mechanical state becomes difficult to assign.
Far from the transition, the solid-like and fluid-like states are unambiguous. 
We therefore train BioPINN only on tissues deep within each regime and test whether it can locate the transition without having seen examples from this region.

We train the network on simulations at a fixed $\beta = 0.02$: solid-like tissues with $0.13 \le \gamma \le 0.18$ ($q_0 \lesssim -3.25$) and fluid-like tissues with $-0.29 \le \gamma \le -0.24$ ($q_0 \gtrsim 6.0$) (pink and green boxes in Fig.~\ref{fig:schematic}(a,b)).
Here $q_0$ is the target value; the observed shape factors of the fluid-like training
tissues are smaller ($\langle q \rangle \approx 4.2$) and lie within the histogram range mentioned.
Each training set contains $N$ tissues, with equal numbers from the two phases. When fewer than $N/2$ simulations are available in either class, we generate additional samples by bootstrapping, that is, by randomly resampling cells from existing simulated tissues.

\subsection*{Neural network architecture}

BioPINN is a small neural network that takes the distribution of cell shape geometries in a tissue and predicts the probability that it is fluid-like, $P_\mathrm{fluid}$.
In the results presented here, we provide the extracted cell shape factors as input. However, the web application \cite{biopinn_web}, described later (Discussion), also accepts raw microscopy images and performs cell segmentation before extracting these features.

\paragraph{Network}: 
The network has two fully connected hidden layers with 16 and 8 ReLU neurons, followed by a sigmoid output, $P_\mathrm{fluid}$.
We train it using binary cross-entropy and the Adam optimizer (learning rate $10^{-3}$, 200 epochs, and mini-batches of 16 tissues).
A 20\% dropout is applied to the first hidden layer to reduce overfitting.

\paragraph{Input data}:
We divide the range of cell shape factors ($3.5$ to $4.6$) into $n_b$ equal bins and use their cumulative distribution as the network input.
This gives a fixed-length representation, independent of the number or ordering of cells, that can be used across tissues of different sizes.
Unlike a plain histogram, the cumulative distribution retains the ordering of shape factor values and provides a smoother representation of the data.
Robustness of this representation to measurement error is assessed in Results.

\paragraph{Averaging}:
For each setting, we train 15 networks with different training samples, initial weights, and bin positions. 
The bin grid is shifted by a random fraction of the bin width between networks.
We report the mean $P_\mathrm{fluid}$ across these networks.

We call the model biophysics-informed because physical knowledge enters through the choice of input---the cell shape factor associated with the rigidity transition---and through the selection and labelling of training data.
Unlike conventional physics-informed neural networks~\cite{raissi2019physics}, however, we do not impose physical equations through the loss function.

\section*{Results}

Having established BioPINN in a controlled setting, we now examine what it can infer from cell geometry alone.
We first test whether it recovers the phase diagram beyond its training regime, then assess its robustness to variations in the network and input data, and finally apply it to spatially heterogeneous biological tissues.

\begin{figure*}
    \centering
    \includegraphics[width=\linewidth]{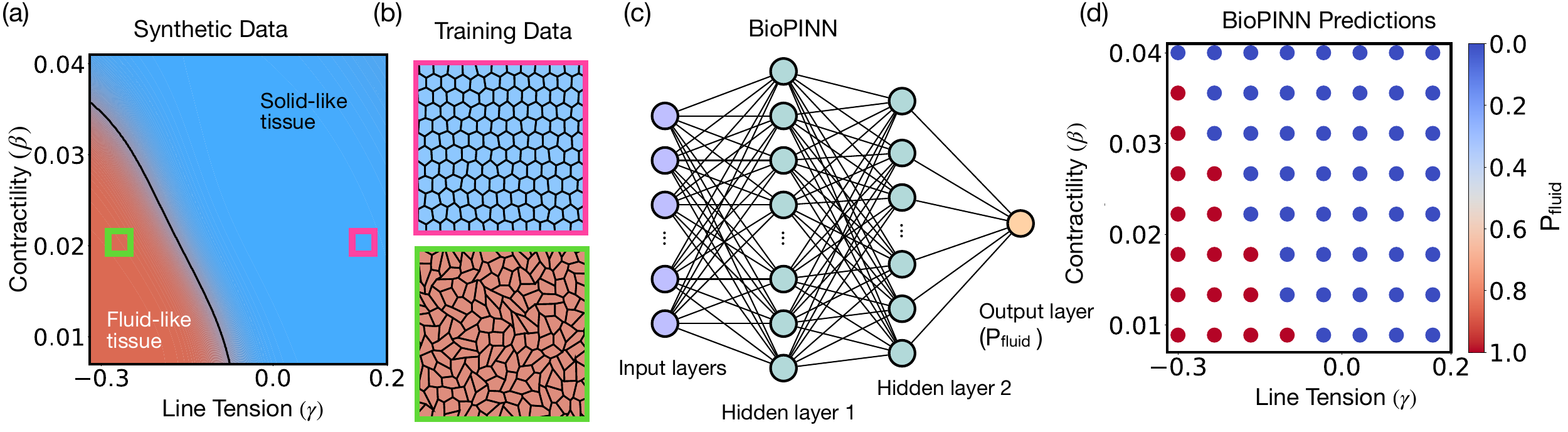}
    \caption{\textbf{Vertex-model phase space and its reconstruction by a biophysics-informed neural network.}
    (a) Phase space of the vertex model spanned by the line tension $\gamma$ and the contractility $\beta$, with a binary color map indicating the mechanical state of the tissue.
    Fluid-like tissues ($q_0 > 3.81$) are shown in red and solid-like tissues ($q_0 < 3.81$) in blue. 
   The black solid line (close to $\gamma = -7.62\,\beta\sqrt{A_0}$) marks the rigidity transition.
    Tissues are fluid-like below this line, where adhesion dominates and contractility is weak, and solid-like above it.
   (b) Representative tissues from the solid-like (pink box) and fluid-like (green box) training regions, both deep within their phases.
    (c) Network architecture: one input node per histogram bin of the shape-factor cumulative distribution, two hidden layers of 16 and 8 neurons, and one output node giving the probability of the tissue to be fluid-like, $P_\mathrm{fluid}$.
    (d) $P_\mathrm{fluid}$, for the test tissues spanning the parameter space in (a).
    Although trained only far from the transition and at a single contractility, the network reconstructs the phase diagram and places the boundary where the shape-factor criterion does.}
    \label{fig:schematic}
\end{figure*}

\subsection*{BioPINN recovers the phase diagram beyond its training regime}

We first test BioPINN on tissues spanning the $(\gamma,\beta)$ plane in Fig.~\ref{fig:schematic}(a).
Since the network was trained at a single contractility ($\beta = 0.02$) and only on tissues far from the transition, this grid probes whether it can locate the transition and generalize to unseen contractilities.

In the simulations, tissues are fluid-like for $q_0>3.81$, corresponding to the phase boundary
$\gamma=-\left( 7.62\,\sqrt{A_0}\, \right)\beta$, consistent with Bi \textit{et al.}~\cite{bi2015density} and close to the boundary of Farhadifar \textit{et al.}~\cite{farhadifar2007influence}.
BioPINN recovers this boundary and correctly identifies both phases across the parameter plane, despite receiving neither $\gamma$ nor $\beta$ as input (Fig.~\ref{fig:schematic}(d)).
This agreement extends even to weak contractility ($\beta\lesssim0.01$), where the test tissues lie furthest from the training line.
This regime corresponds to a weak cell cortex, as can occur when myosin~II is partially inhibited by blebbistatin or Y-27632~\cite{straight2003dissecting,uehata1997calcium}.
Here, line tension dominates the perimeter energy.
For $\gamma<0$, adhesion favours longer junctions, which weak contractility cannot oppose, allowing cells to elongate and exchange neighbours freely ($q_0\gg3.81$).
For $\gamma>0$, tension favours shorter junctions, keeping cells compact ($q_0<0$).
BioPINN correctly identifies these limits as fluid-like and solid-like, respectively, with the transition just below $\gamma=0$, as in the simulations.

To quantify how precisely BioPINN locates the transition, we next examine tissues sampled densely around the phase boundary and test the sensitivity of its predictions to network and data choices.

\subsection*{BioPINN remains robust across network and data variations}

The phase diagram in Fig.~\ref{fig:schematic}(d) was obtained using a particular network architecture, training set and input representation.
To test how sensitive the predictions are to these choices, and how well they survive the imperfect shape measurements and small fields of view of experiments, we vary one parameter at a time and evaluate the predictions on test tissues sampled densely across the transition (Figs.~\ref{fig:error} and~\ref{fig:robustness}).

We quantify the deviation from the ground truth as
\begin{equation}
\mathcal{E} =
\left\langle \left| P_\mathrm{fluid} - \Theta(q_0 - 3.81) \right| \right\rangle \times 100\% ,
\label{eqn:error}
\end{equation}
here, $<>$ denotes average over the 50 test tissues.
At the chosen parameters $\mathcal{E}$ ranges from $1.9\pm0.4\%$ to  $2.7 \pm 0.6\%$ (black curves in row~I and black open circles in row~II of Figs.~\ref{fig:error} and~\ref{fig:robustness}).

\subsubsection*{Robustness to network design and measurement quality}

\begin{figure*}
    \centering
    \includegraphics[width=\linewidth]{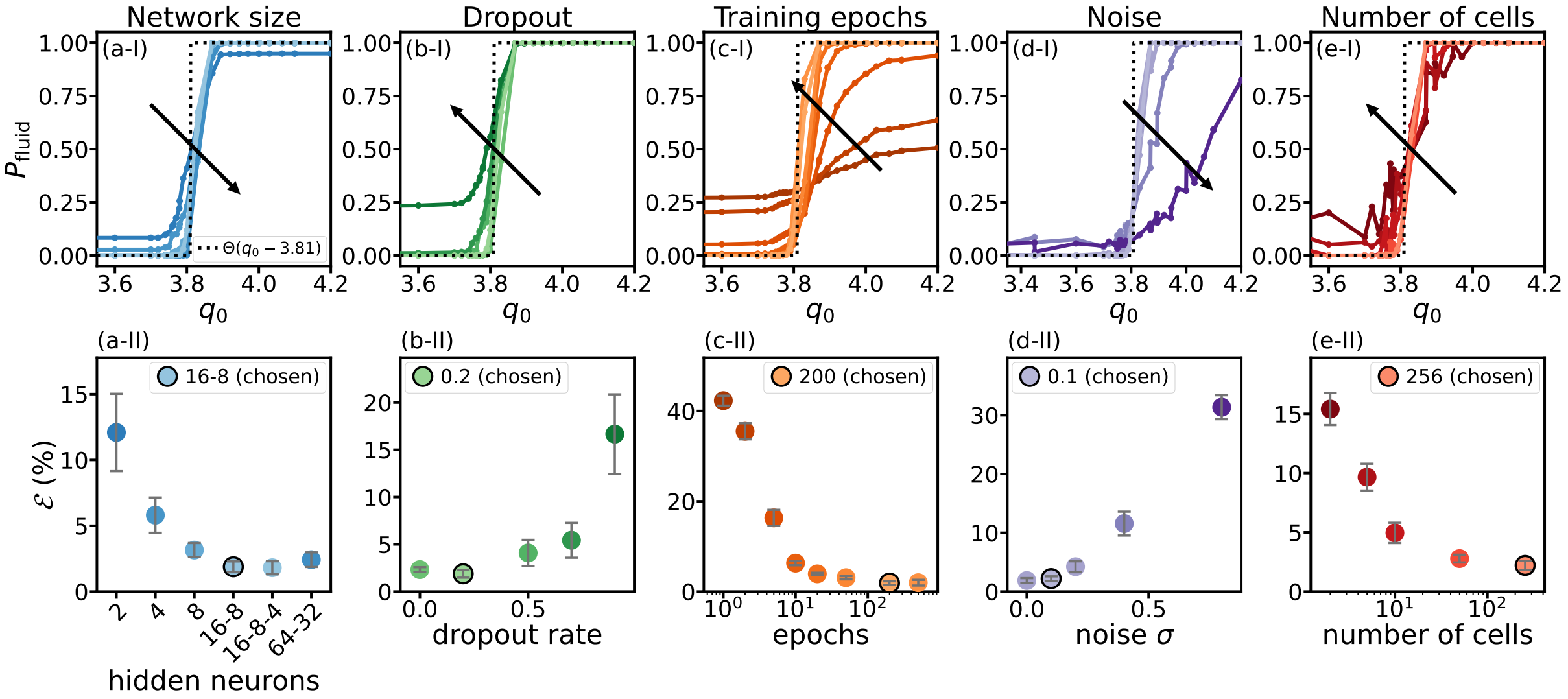}
    \caption{\textbf{Dependence of the prediction on the network design and on the quality of the measured shape factors.}
    Each column varies one parameter; all others are kept at the chosen values used for Fig.~\ref{fig:schematic}(d): two hidden layers of 16 and 8 neurons, dropout rate 0.2, 200 training epochs, $N = 500$ training tissues and $n_b = 50$ bins.
    Row I (a-$\textsf{I}$--e-$\textsf{I}$) shows $P_\mathrm{fluid}$ as a function of the target shape index $q_0 = -\gamma/(2\beta\sqrt{A_0})$ for test tissues along $\beta = 0.01778$ and $\gamma = -0.16667$. The colored curves correspond to different network configurations or parameter values. The arrow indicates the direction of increasing values of the varied parameter. Predictions are averaged over 15 networks. The dotted line shows the simulation ground truth, $\Theta(q_0 - 3.81)$.
    Row II (a-$\textsf{II}$--e-$\textsf{II}$) shows the error $\mathcal{E}$ (Eq.~\eqref{eqn:error}) for each configuration or parameter value. The black open circle marks the chosen value. Points show the mean over 15 networks, and bars indicate the standard error of the mean.
    (a-$\textsf{I}$,$\textsf{II}$) Network size. We compare one hidden layer with 2, 4 or 8 neurons; two hidden layers with 16 and 8 neurons (chosen); three hidden layers with 16, 8 and 4 neurons; and two hidden layers with 64 and 32 neurons.
    (b-$\textsf{I}$,$\textsf{II}$) Dropout rate, defined as the fraction of first-layer neurons switched off at each training step. Values range from 0 to 0.9, with 0.2 as the chosen value.
    (c-$\textsf{I}$,$\textsf{II}$) Number of training epochs, varied from 1 to 500, with 200 as the chosen value.
    (d-$\textsf{I}$,$\textsf{II}$) Effect of measurement noise. Gaussian noise with standard deviation $\sigma$, varied from 0 to 0.8, is added to the shape factor of every cell in the test tissues; $\sigma = 0.1$ is the chosen value.
    (e-$\textsf{I}$,$\textsf{II}$) Effect of the number of cells sampled from each test tissue, varied from 2 to all 256 cells (chosen), with noise $\sigma = 0.1$.}
    \label{fig:error}
\end{figure*}

We first vary the network architecture.
A single hidden layer with two neurons cannot resolve the transition, while two hidden layers with 16 and 8 neurons capture it accurately.
Wider networks or an additional layer offer no further improvement (Fig.~\ref{fig:error}(a)). 
We therefore retain this compact architecture.

\noindent Dropout rates up to $\sim0.2$ have little effect on predictions, whereas higher rates degrade performance (Fig.~\ref{fig:error}(b)).
Similarly, predictions improve with training and reach a plateau after approximately 100 epochs (Fig.~\ref{fig:error}(c)).

\noindent We next test sensitivity to errors in cell-shape measurements.
Adding Gaussian noise to individual shape factors leaves the predicted transition largely unchanged at moderate noise levels, but degrades it at high noise (Fig.~\ref{fig:error}(d)).
We also test four non-Gaussian perturbations (Fig.~\ref{fig:noise_robustness}): elongated cells and isolated outliers, which occur naturally in tissues, and segmentation errors and heavy-tailed noise, which arise during image analysis.
We compare the cumulative-histogram network with logistic regression, a network trained on the plain histogram, and conventional classification using the mean and median shape factors.
Across all four perturbations, the cumulative-histogram network gives the best overall performance (Fig.~\ref{fig:noise_robustness}(a–d)).
The mean is highly sensitive to extreme cells and fails even with a few outliers. 
The median is robust to isolated outliers (Fig.~\ref{fig:noise_robustness}(d)) The median is robust to a single outlier (Fig.~S1(d)), but becomes unreliable when multiple cells are perturbed (Fig.~\ref{fig:noise_robustness}(a–c)).
The full distribution of cell geometry allows the network to capture information across the tissue, making its prediction less sensitive to changes in a subset of cells than a single average shape factor.

\noindent Finally, we vary the number of cells used to construct the input distribution.
Predictions remain reliable with fewer cells until the sample becomes too small to resolve the shape distribution.
The error approaches its plateau for $\sim 50$--$100$ cells, but remains
$\sim 5\%$ even with $\sim 10$ cells (Fig.~\ref{fig:error}(e)). 
This allows tissue state to be inferred from small local neighborhoods at the cost of larger uncertainty.

\subsubsection*{Robustness to training-set size and input resolution}

\begin{figure}
    \centering
    \includegraphics[width=\linewidth]{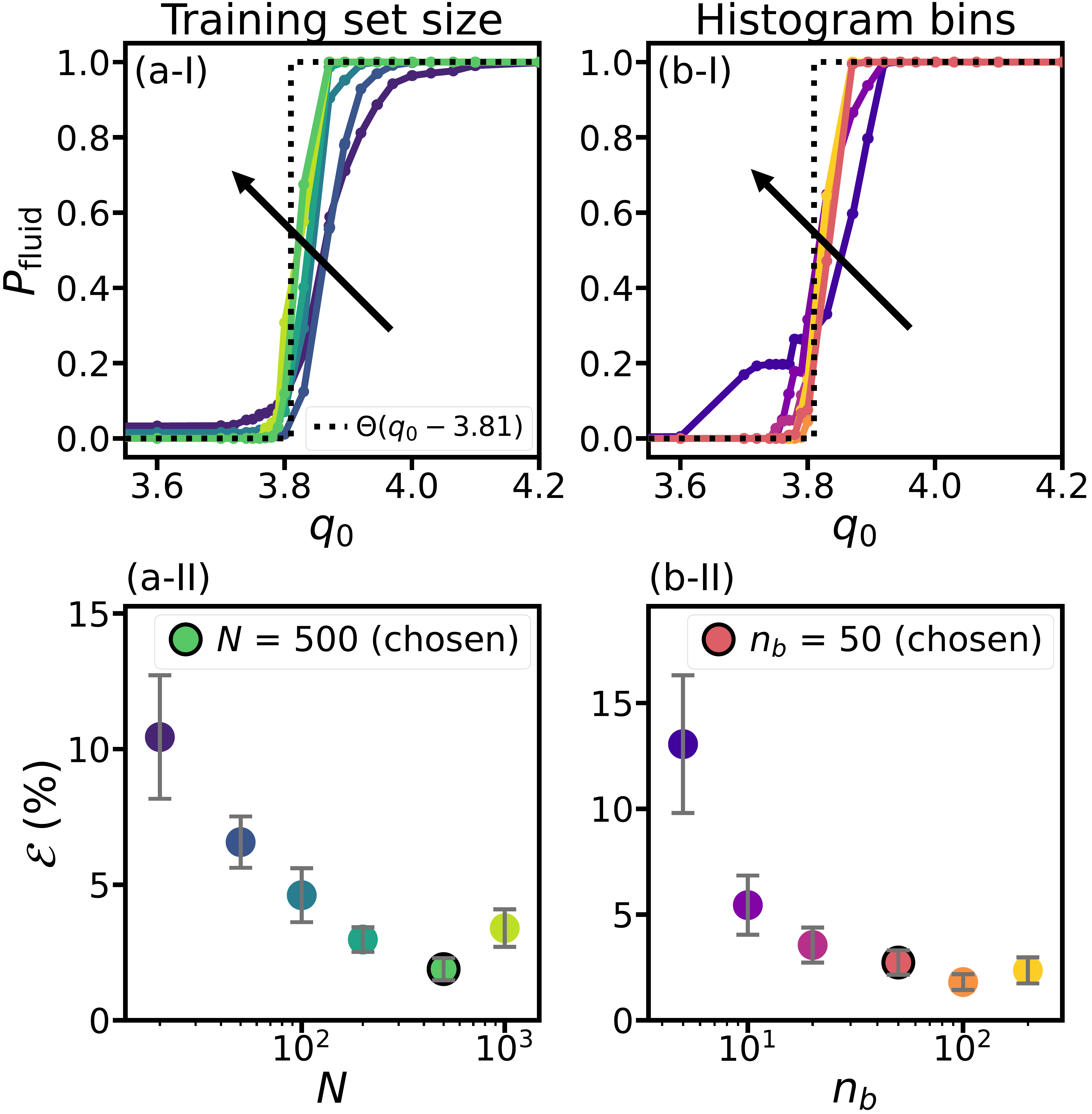}
    \caption{\textbf{Dependence of the prediction on the training-set size and on the input resolution.}
    (a) Number of training tissues, $N = 20$, 50, 100, 200, 500 (chosen) and 1000, with half from each class and $n_b = 50$.
    (b) Number of cumulative histogram bins, $n_b = 5$, 10, 20, 50 (chosen), 100 and 200, with $N = 500$.
    All other parameters are kept at the values used in Fig.~\ref{fig:error}, and test shape factors are noise-free.
    Panels I and II follow the same conventions as in Fig.~\ref{fig:error}.}
    \label{fig:robustness}
\end{figure}

We next vary the number of simulated tissues used for training.
With fewer than \blue{$N\sim50$} tissues, the predicted transition is broad and shifted towards larger $q_0$. Increasing the training set sharpens the transition and brings it closer to the known phase boundary, until the improvement saturates (Fig.~\ref{fig:robustness}(a)).

\noindent The number of histogram bins determines how finely cell-shape distributions are resolved. Too few bins obscure the differences between the two phases near the transition, whereas increasing the resolution improves classification. Beyond a certain number of bins, however, predictions change little (Fig.~\ref{fig:robustness}(b)). 
Our choice of \blue{$n_b=50$} bins lies within this plateau.

\noindent These tests show that BioPINN does not require a large network or an extensive training set. 
It retains accurate predictions in the presence of moderate measurement noise and with local samples containing relatively few cells, provided the input histogram resolves the differences between the two phases.
This makes it possible to apply BioPINN not only to whole tissues but also to local regions of segmented microscopy images, allowing spatial variations in tissue state to be resolved.

We therefore apply BioPINN to local neighborhoods, using the shape factors of cells within a radius \(R\) of each cell to predict its \(P_\mathrm{fluid}\) (Methods).
This allows us to resolve spatial variations in tissue state.
We first apply this approach to a simulated presomitic mesoderm (PSM) explant, where an anterior--posterior gradient in cell motility drives posterior fluidization.
Since BioPINN was trained only on passive tissues, this system also tests whether it can identify fluidization driven by a mechanism absent from its training data.

\subsection*{BioPINN detects motility-driven fluidization in the presomitic mesoderm}

\begin{figure*}
    \centering
    \includegraphics[width=\linewidth]{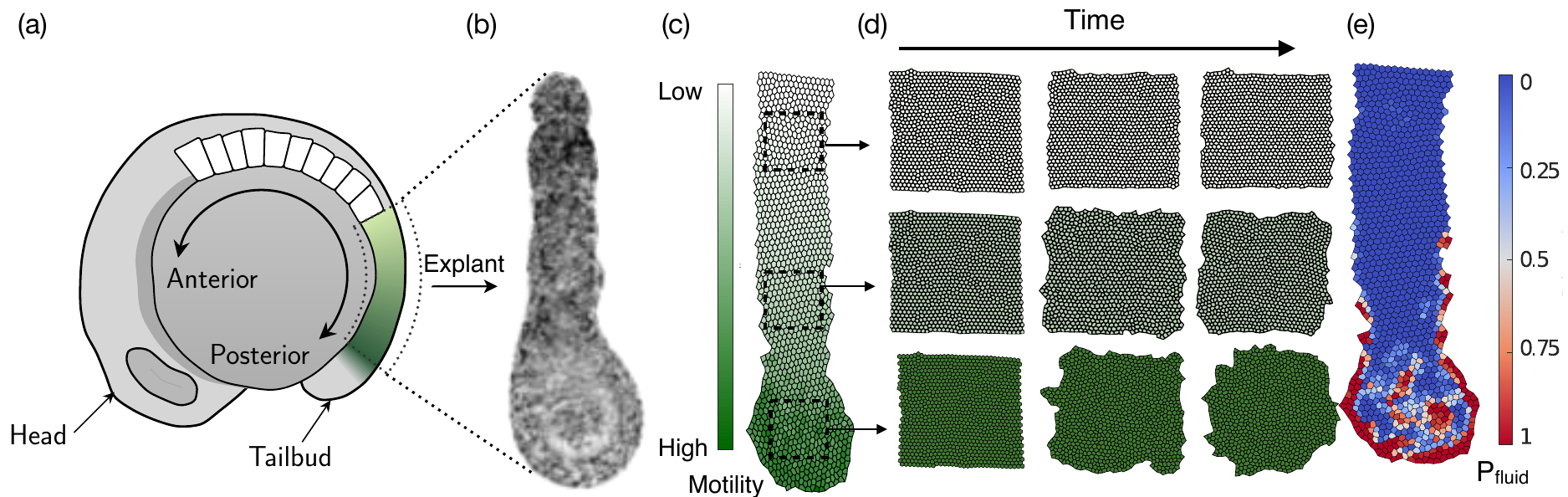}
    \caption{\textbf{BioPINN detects the motility-driven fluidization of a presomitic mesoderm (PSM) explant.}
    (a) Schematic of an embryo during body-axis elongation. The PSM (green) extends from the tailbud (posterior) toward the anterior; the explant is cut from this region.
    (b) PSM explant in vitro, which rounds up at its posterior end (bottom) into a pear-like shape.
    Image from~\cite{michaut2025extracellular} with permission.
   (c) Active vertex-model simulation of the explant, with random, apolar cell motility varying along the posterior-to-anterior axis (green: high, white: low) and the passive mechanical parameters  corresponding to a target shape index $q_0 \ll 3.81$.
   The motility gradient reproduces the pear-like shape.
   (d) Isolated pieces cut from the three regions indicated by arrows in (c), simulated with open boundaries and shown at three successive times: the more motile posterior pieces (bottom) round up faster than the less motile anterior ones (top).
   (e) $P_\mathrm{fluid}$ predicted by BioPINN for every cell of the simulated explant in (c).
   It is highest along the posterior boundary, mixed in the posterior interior, and solid-like toward the anterior.}
    \label{fig:bulging}
\end{figure*}

During body-axis elongation, the presomitic mesoderm (PSM) experiences a posterior-to-anterior gradient in FGF signalling, accompanied by a corresponding gradient in cell motility (Fig.~\ref{fig:bulging}(a))~\cite{mongera2018fluid,benazeraf2010random,regev2022rectified}.
The posterior PSM is fluid-like, whereas the anterior region is more solid-like~\cite{mongera2018fluid}.
In explants, this mechanical gradient produces a characteristic pear-like shape, as the posterior region rounds up~\cite{regev2022rectified,islam2025motility} (Fig.~\ref{fig:bulging}(b)).

To test whether BioPINN can detect this spatial variation from cell shapes alone, we simulate the explant using a vertex model with randomly directed cell motility that decreases from posterior to anterior (Fig.~\ref{fig:bulging}(c))~\cite{islam2025motility}.
The simulated tissue develops the characteristic pear-like shape.
Moreover, isolated pieces cut from different positions reveal that motility alone is sufficient to produce the mechanical gradient: posterior pieces round up, while anterior pieces retain their initial shape over the same simulation time (Fig.~\ref{fig:bulging}(d))~\cite{regev2022rectified,islam2025motility}.

Applied to the cell shape distributions, BioPINN recovers the spatial gradient in tissue fluidity along the PSM with $P_{\rm fluid}$ being highest in the posterior and decreasing towards the anterior (Fig.~\ref{fig:bulging}(e)).
This is consistent with the faster rounding of isolated posterior explants (Fig.~\ref{fig:bulging}(d)).
The signal is strongest at the posterior boundary, where motile cells can deform more easily at a free edge. 
However, the posterior interior also contains a mixture of fluid-like and solid-like cells, while the anterior boundary remains solid-like.
Thus, the pattern is not simply an edge effect, but reflects a broader spatial gradient in tissue fluidity.
Although trained only on passive tissues, BioPINN detects the fluid-like state generated by active cell motility.
This shows that it can recognize the cell-shape signature of fluidization even when the underlying mechanism differs from that in its training data.

Having established that BioPINN can detect fluidization driven by cell motility in simulations, we next apply it to experimental images of the \textit{notum} during thorax closure, to examine how it captures tissue-state patterns in a living epithelium.

\subsection*{BioPINN maps tissue fluidity from experimental images of \textit{Drosophila} thorax closure}

\begin{figure*}
    \centering
    \includegraphics[width=\linewidth]{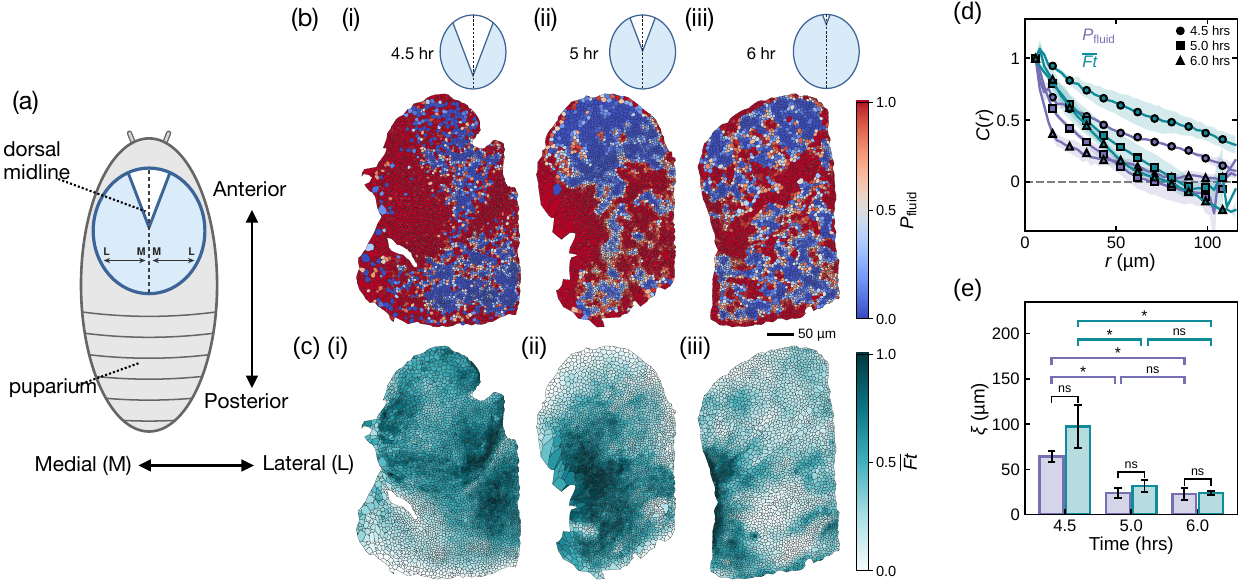}
    \caption{\textbf{BioPINN applied to the closing thorax epithelium of the \textit{Drosophila} pupa.}
    (a) Dorsal view of a pupa, 4.5--6~h after puparium formation (APF); blue: notum, whose left and right heminota close at the dorsal midline. M, medial; L, lateral.
    (b) $P_\mathrm{fluid}$ of every cell of the right heminotum at (i) 4.5~h, (ii) 5~h and (iii) 6~h APF, predicted from the shape factors of all cells whose centers lie within $R = 8.2\,\mu$m of the cell's center (Methods).
    Insets: schematic of the gap between the heminota at each time.
    (i) At 4.5~h large patches of fluid-like tissue extend toward the medial side, along which the heminota close; (ii) at 5~h the anterior region is largely solid-like, while fluid-like tissue persists
    along the medial edge and in the posterior region; (iii) at 6~h, after the heminota have met, the fluid-like regions are fragmented into smaller patches interspersed with solid-like tissue.
    (c) Fat level per cell, $\overline{Ft}$ (Ft intensity divided by cell perimeter), in the same tissues, rescaled to $[0, 1]$ in each tissue.
   (d) Spatial correlation $C(r)$ of $P_\mathrm{fluid}$ (purple) and $\overline{Ft}$ (teal), averaged over three samples at each time point (circles: 4.5~h, squares: 5~h, triangles: 6~h); lines: exponential fits; shading: standard error.
    (e) Correlation length $\xi$ from fits $C = C_0\,e^{-r/\xi}$, mean $\pm$ standard error at 4.5, 5 and 6~h.
    Colored brackets: Tukey--Kramer tests between time points for each quantity; black brackets: paired $t$-tests between the two quantities at each time; $^{*}p < 0.05$, $^{**}p < 0.01$, ns: not significant.}
    \label{fig:drosophila}
\end{figure*}

We next apply BioPINN to the notum of the \textit{Drosophila} pupa during thorax closure, when the two heminota spread towards the dorsal midline and fuse between 4.5 and 6~h after puparium formation (APF) (Fig.~\ref{fig:drosophila}(a))~\cite{kumar2020heterophilic, athilingam2022proximate}.
From segmented images of the right heminotum, we calculate the shape factor of each cell and apply BioPINN to its local neighborhood (Methods).

The predicted tissue state changes in both space and time as closure proceeds
(Fig.~\ref{fig:drosophila}(b)).
At 4.5~h, large fluid-like patches extend towards the medial side, along which the heminota close.
By 5~h, the anterior region becomes largely solid-like, while fluid-like tissue persists along the medial edge and posteriorly.
By 6~h, after the heminota meet, the fluid-like regions break up into smaller, scattered patches (Fig.~\ref{fig:drosophila}(b-iii)).

To compare this evolving pattern with an independent measure of tissue organization, we examine the distribution of Fat (Ft), an atypical cadherin involved in cell--cell interactions and planar cell polarity, whose junctional localization has been characterized during thorax closure~\cite{kumar2020heterophilic, athilingam2022proximate}.
We quantify its spatial distribution through the local mean $\overline{Ft}$ (Fig.~\ref{fig:drosophila}(c)) and compare its correlation length with that of the predicted fluidity (Fig.~\ref{fig:drosophila}(d)).
The correlation length of $P_\mathrm{fluid}$ decreases from 
$64\pm6~\mu\text{m}$ at 4.5~h to $24\pm6~\mu\text{m}$ at 5~h and $23\pm 7~\mu\text{m}$ at 6~h.
For $\overline{Ft}$, it decreases from $97\pm24\,\mu$m to $31\pm7\,\mu$m and $24\pm2\,\mu$m, respectively (Fig.~\ref{fig:drosophila}(e)).
Both decreases are significant (one-way ANOVA, $p=0.003$ for $P_\mathrm{fluid}$ and $p=0.03$ for $\overline{Ft}$), with significant differences between 4.5~h and each later time point ($p<0.05$).
At each time point, however, the correlation lengths of the two quantities do not differ significantly (Fig.~\ref{fig:drosophila}(e)) (paired $t$-tests, $p>0.3$).

Thus, although the local values of $P_\mathrm{fluid}$ and $\overline{Ft}$ are not significantly correlated, their spatial patterns share a similar characteristic length scale, which decreases as thorax closure proceeds.
This correspondence indicates that the tissue state inferred from BioPINN and the patterning of junctional Ft undergo similar changes in their spatial organization, without implying a direct relationship between the two.

\section*{Discussion}

In this work, we have introduced BioPINN, a biophysics-informed neural network that infers the mechanical state of epithelial tissues from cell shape distributions.
Trained only on simulated tissues deep within the solid-like and fluid-like phases, BioPINN identifies the rigidity transition without ever seeing it during training and generalizes beyond the range of parameters used to train it.
It also predicts tissue fluidity in spatially heterogeneous systems, as demonstrated in a simulated presomitic mesoderm and experimental images of the \textit{Drosophila} notum.

BioPINN illustrates an approach to physics-informed machine learning in which physical knowledge guides the construction of the learning problem, rather than the network architecture or loss function.
We choose cell shape distributions as the input representation, allowing the network to learn collective mechanical behavior directly from tissue geometry.
The distribution retains information about the collective geometry of a tissue that is not captured by individual or averaged shape factor.
Representing it as a histogram provides a fixed-dimensional input, regardless of how many cells are sampled. 
This avoids the need for a fixed number of cells as input, allowing the network to be applied to datasets of different sizes without changing its architecture.
Further, the shape factor ($\mathrm{Perimeter}/\sqrt{\mathrm{Area}}$) is dimensionless and therefore independent of the absolute scale of a cell. 
A given shape is thus represented in the same way whether it belongs to a small or a large cell.
These choices allow a compact network to learn collective mechanical behavior from cell geometry, without relying on tissue-specific features.

This representation also underlies the transferability of BioPINN across biological systems.
The same trained network can be applied even when the mechanisms driving changes in tissue mechanics differ.
In the presomitic mesoderm, it detects fluidization driven by cell motility, while in the \textit{Drosophila} notum it captures the evolving spatial organization of tissue fluidity during thorax closure.
In the notum, the correlation length of predicted fluidity decreases over time, in agreement with the corresponding decrease in the spatial correlation length of junctional Fat (Ft).
This agreement is at the level of spatial length scales, rather than local values; whether the two patterns are mechanistically coupled, for example through Fat--Dachsous signalling, remains an open question.
More generally, these applications show how cell geometry can provide a route to inferring tissue mechanics across systems without retraining the network for each tissue.

By extracting spatially resolved mechanical information directly from segmented cell boundaries, BioPINN offers a complementary approach to studying tissue mechanics, particularly where invasive measurements are difficult.
Such maps can help identify regions and stages of development for further mechanical investigation.
To make the approach accessible, we have developed a web application that maps solid-like and fluid-like regions directly from microscopy images 
(\href{https://thesahilgit.github.io/biopinn/}{BioPINN}~\cite{biopinn_web})

The present framework distinguishes between solid-like and fluid-like states.
An important extension would be to infer continuous mechanical parameters, such as the target shape index $q_0=-\gamma/(2\beta\sqrt{A_0})$, providing a spatial measure of the balance between adhesion and contractility.
More broadly, BioPINN suggests that choosing a physically meaningful representation of microscopic configurations can be as important as the learning architecture itself, allowing relatively simple networks to infer complex collective behavior.

\section*{Methods}

\subsection*{Application to tissue images}

For each segmented tissue image, we calculate the shape factor $q=P/\sqrt{A}$ of every cell from its outline.
To obtain a spatial map of tissue state, we apply BioPINN locally around each cell.
For a given cell, we collect all cells whose centers lie within a radius $R=8.2\,\mu$m (16 pixels) of its center, including the cell itself.
This radius is about $1.5$ cell diameters and includes a cell and its immediate neighbors ($\sim 10$ cells), over which neighbor exchanges occur. 
We use this small neighborhood to retain spatial detail. 
Larger windows smooth the map and introduce correlations over larger distances.
The cumulative histogram of their shape factors is used as the network input, and the resulting $P_\mathrm{fluid}$ is assigned to the central cell.
Repeating this procedure for every cell gives a cell-resolved map of $P_\mathrm{fluid}$ across the tissue.

\textit{Spatial correlations.}
For a per-cell quantity $f$, we calculate the spatial correlation function
\[
C(r)=\frac{\langle \delta f_i\,\delta f_j\rangle_r}
{\langle \delta f^2\rangle},
\]
where $\delta f_i=f_i-\langle f\rangle$, and the numerator is averaged over pairs of cells whose centroids are separated by a distance $r$.
The correlation length $\xi$ is obtained by fitting
\[
C = C_0\,e^{-r/\xi}
\].

The junctional Fat level, $\overline{Ft}$, is calculated for each cell as its Ft intensity divided by its perimeter.
To limit the influence of extreme measurements, we exclude cells whose $\ln\overline{Ft}$ exceeds the upper quartile by more than three interquartile ranges.
These cells account for at most $0.3\%$ of the population and are excluded from the analysis of both $\overline{Ft}$ and $P_\mathrm{fluid}$.

\subsection*{Statistical analysis}

We use one-way analysis of variance (ANOVA) to test for differences in correlation length across the three developmental time points (4.5, 5, and 6~h APF), separately for $P_\mathrm{fluid}$ and $\overline{Ft}$.
When the ANOVA indicates a significant difference, we use the Tukey--Kramer post hoc test to identify differences between pairs of time points.

At each time point, we compare the correlation lengths of $P_\mathrm{fluid}$ and $\overline{Ft}$ using paired $t$-tests, with the two measurements paired by tissue.
All tests are two-sided, and statistical significance is assessed at $p<0.05$.

\section*{Acknowledgments}

All simulations were performed on the \textit{PARAM Seva} and \textit{PARAM Rudra} supercomputers under the \textit{National Supercomputing Mission, India}, the \textit{IITH Kanad cluster}, and a local high-performance workstation.\\
S.I. acknowledges the Prime Minister Research Fellowship (PMRF, ID-2002732) for financial support through a research fellowship.
A. G. acknowledges SERB-DST (India) Projects MTR/2022/000232, CRG/2023/007056-G, DST (India) grant no. \\
DST/NSM/R\&D\_HPC\_Applications/2021/05 and grant no.
SR/FST/PSI-215/2016, and 
IITH for Seed Grant No. \\IITH/2020/09.
M.S.R. acknowledges the SERB (India) project SRG/2021/001020 and 
IIT Hyderabad for financial support.
\section*{Code \& Data availability}
The vertex-model simulation code is available at \url{https://github.com/TheSahilGit/Active_Vertex_Model}.
The web application, which implements the BioPINN method described in this paper, is available at \url{https://thesahilgit.github.io/biopinn/}~\cite{biopinn_web}.
The presomitic mesoderm simulation was performed as described in Ref.~\cite{islam2025motility}, using the same parameters and the vertex-model code above.
The \textit{Drosophila} notum images analyzed in Fig.~\ref{fig:drosophila} were acquired by the authors for this study following the protocols described in Ref.~\cite{kumar2020heterophilic}.
The raw images and segmentations are available from the corresponding author upon reasonable request. 
The data underlying the figures are available from the corresponding author upon reasonable request.

\bibliography{Citations}

@article{carrasquilla2017machine,
  title={Machine learning phases of matter},
  author={Carrasquilla, Juan and Melko, Roger G},
  journal={Nature physics},
  volume={13},
  number={5},
  pages={431--434},
  year={2017},
  publisher={Nature Publishing Group UK, London}
}

@article{bi2015density,
  title={A density-independent rigidity transition in biological tissues},
  author={Bi, Dapeng and Lopez, JH and Schwarz, Jennifer M and Manning, M Lisa},
  journal={Nature Physics},
  volume={11},
  number={12},
  pages={1074--1079},
  year={2015},
  publisher={Nature Publishing Group UK, London}
}

@article{farhadifar2007influence,
  title={The influence of cell mechanics, cell-cell interactions, and proliferation on epithelial packing},
  author={Farhadifar, Reza and R{\"o}per, Jens-Christian and Aigouy, Benoit and Eaton, Suzanne and J{\"u}licher, Frank},
  journal={Current biology},
  volume={17},
  number={24},
  pages={2095--2104},
  year={2007},
  publisher={Elsevier}
}

@article{nagai2001dynamic,
  title={A dynamic cell model for the formation of epithelial tissues},
  author={Nagai, Tatsuzo and Honda, Hisao},
  journal={Philosophical Magazine B},
  volume={81},
  number={7},
  pages={699--719},
  year={2001},
  publisher={Taylor \& Francis}
}

@article{raissi2019physics,
  title={Physics-informed neural networks: A deep learning framework for solving forward and inverse problems involving nonlinear partial differential equations},
  author={Raissi, Maziar and Perdikaris, Paris and Karniadakis, George E},
  journal={Journal of Computational physics},
  volume={378},
  pages={686--707},
  year={2019},
  publisher={Elsevier}
}

@article{straight2003dissecting,
  title={Dissecting temporal and spatial control of cytokinesis with a myosin II Inhibitor},
  author={Straight, Aaron F and Cheung, Amy and Limouze, John and Chen, Irene and Westwood, Nick J and Sellers, James R and Mitchison, Timothy J},
  journal={Science},
  volume={299},
  number={5613},
  pages={1743--1747},
  year={2003},
  publisher={American Association for the Advancement of Science}
}

@article{uehata1997calcium,
  title={Calcium sensitization of smooth muscle mediated by a Rho-associated protein kinase in hypertension},
  author={Uehata, Masayoshi and Ishizaki, Toshimasa and Satoh, Hiroyuki and Ono, Takashi and Kawahara, Toshio and Morishita, Tamami and Tamakawa, Hiroki and Yamagami, Keiji and Inui, Jun and Maekawa, Midori and others},
  journal={Nature},
  volume={389},
  number={6654},
  pages={990--994},
  year={1997},
  publisher={Nature Publishing Group UK, London}
}

@article{mongera2018fluid,
  title={A fluid-to-solid jamming transition underlies vertebrate body axis elongation},
  author={Mongera, Alessandro and Rowghanian, Payam and Gustafson, Hannah J and Shelton, Elijah and Kealhofer, David A and Carn, Emmet K and Serwane, Friedhelm and Lucio, Adam A and Giammona, James and Camp{\`a}s, Otger},
  journal={Nature},
  volume={561},
  number={7723},
  pages={401--405},
  year={2018},
  publisher={Nature Publishing Group UK, London}
}

@article{benazeraf2010random,
  title={A random cell motility gradient downstream of FGF controls elongation of an amniote embryo},
  author={B{\'e}naz{\'e}raf, Bertrand and Francois, Paul and Baker, Ruth E and Denans, Nicolas and Little, Charles D and Pourqui{\'e}, Olivier},
  journal={Nature},
  volume={466},
  number={7303},
  pages={248--252},
  year={2010},
  publisher={Nature Publishing Group UK, London}
}

@article{michaut2025extracellular,
  title={Extracellular volume expansion drives vertebrate axis elongation},
  author={Michaut, Arthur and Mongera, Alessandro and Gupta, Anupam and Tarazona, Oscar A and Serra, Mattia and Kefala, Georgia-Maria and Rigoni, Pietro and Lee, Jong Gwan and Rivas, Felipe and Hall, Adam R and others},
  journal={Current Biology},
  volume={35},
  number={4},
  pages={843--853},
  year={2025},
  publisher={Elsevier}
}

@article{regev2022rectified,
  title={Rectified random cell motility as a mechanism for embryo elongation},
  author={Regev, Ido and Guevorkian, Karine and Gupta, Anupam and Pourqui{\'e}, Olivier and Mahadevan, L},
  journal={Development},
  volume={149},
  number={6},
  pages={dev199423},
  year={2022},
  publisher={The Company of Biologists Ltd}
}

@article{islam2025motility,
  title={Motility-Driven Viscoelastic Control of Tissue Morphology in Presomitic Mesoderm},
  author={Islam, Sahil and Rizvi, Mohd and Gupta, Anupam},
  journal={arXiv preprint arXiv:2510.24314},
  year={2025}
}

@article{kumar2020heterophilic,
  title={Heterophilic cell--cell adhesion of atypical cadherins Fat and Dachsous regulate epithelial cell size dynamics during Drosophila thorax morphogenesis},
  author={Kumar, Amit and Rizvi, Mohd Suhail and Athilingam, Thamarailingam and Parihar, Saurabh Singh and Sinha, Pradip},
  journal={Molecular Biology of the Cell},
  volume={31},
  number={7},
  pages={546--560},
  year={2020},
  publisher={The American Society for Cell Biology}
}

@article{wang2020anisotropy,
  title={Anisotropy links cell shapes to tissue flow during convergent extension},
  author={Wang, Xun and Merkel, Matthias and Sutter, Leo B and Erdemci-Tandogan, Gonca and Manning, M Lisa and Kasza, Karen E},
  journal={Proceedings of the National Academy of Sciences},
  volume={117},
  number={24},
  pages={13541--13551},
  year={2020},
  publisher={National Academy of Sciences}
}

@article{bi2016motility,
  title={Motility-driven glass and jamming transitions in biological tissues},
  author={Bi, Dapeng and Yang, Xingbo and Marchetti, M Cristina and Manning, M Lisa},
  journal={Physical Review X},
  volume={6},
  number={2},
  pages={021011},
  year={2016},
  publisher={APS}
}

@article{angelini2011glass,
  title={Glass-like dynamics of collective cell migration},
  author={Angelini, Thomas E and Hannezo, Edouard and Trepat, Xavier and Marquez, Manuel and Fredberg, Jeffrey J and Weitz, David A},
  journal={Proceedings of the National Academy of Sciences},
  volume={108},
  number={12},
  pages={4714--4719},
  year={2011},
  publisher={National Academy of Sciences}
}

@article{park2015unjamming,
  title={Unjamming and cell shape in the asthmatic airway epithelium},
  author={Park, Jin-Ah and Kim, Jae Hun and Bi, Dapeng and Mitchel, Jennifer A and Qazvini, Nader Taheri and Tantisira, Kelan and Park, Chan Young and McGill, Maureen and Kim, Sae-Hoon and Gweon, Bomi and others},
  journal={Nature materials},
  volume={14},
  number={10},
  pages={1040--1048},
  year={2015},
  publisher={Nature Publishing Group UK, London}
}

@article{serwane2017vivo,
  title={In vivo quantification of spatially varying mechanical properties in developing tissues},
  author={Serwane, Friedhelm and Mongera, Alessandro and Rowghanian, Payam and Kealhofer, David A and Lucio, Adam A and Hockenbery, Zachary M and Camp{\`a}s, Otger},
  journal={Nature methods},
  volume={14},
  number={2},
  pages={181--186},
  year={2017},
  publisher={Nature Publishing Group US, New York}
}

@article{van2017learning,
  title={Learning phase transitions by confusion},
  author={Van Nieuwenburg, Evert PL and Liu, Ye-Hua and Huber, Sebastian D},
  journal={Nature Physics},
  volume={13},
  number={5},
  pages={435--439},
  year={2017},
  publisher={Nature Publishing Group UK, London}
}

@article{hannezo2022rigidity,
  title={Rigidity transitions in development and disease},
  author={Hannezo, Edouard and Heisenberg, Carl-Philipp},
  journal={Trends in Cell Biology},
  volume={32},
  number={5},
  pages={433--444},
  year={2022},
  publisher={Elsevier}
}

@article{hutson2003forces,
  title={Forces for morphogenesis investigated with laser microsurgery and quantitative modeling},
  author={Hutson, M Shane and Tokutake, Yoichiro and Chang, Ming-Shien and Bloor, James W and Venakides, Stephanos and Kiehart, Daniel P and Edwards, Glenn S},
  journal={Science},
  volume={300},
  number={5616},
  pages={145--149},
  year={2003},
  publisher={American Association for the Advancement of Science}
}

@article{guirao2015unified,
  title={Unified quantitative characterization of epithelial tissue development},
  author={Guirao, Boris and Rigaud, Stephane U and Bosveld, Floris and Bailles, Ana{\"\i}s and Lopez-Gay, Jesus and Ishihara, Shuji and Sugimura, Kaoru and Graner, Fran{\c{c}}ois and Bella{\"\i}che, Yohanns},
  journal={Elife},
  volume={4},
  pages={e08519},
  year={2015},
  publisher={eLife Sciences Publications, Ltd}
}

@article{roffay2021inferring,
  title={Inferring cell junction tension and pressure from cell geometry},
  author={Roffay, Chlo{\'e} and Chan, Chii J and Guirao, Boris and Hiiragi, Takashi and Graner, Fran{\c{c}}ois},
  journal={Development},
  volume={148},
  number={18},
  pages={dev192773},
  year={2021},
  publisher={The Company of Biologists Ltd}
}

@misc{biopinn_web,
  author       = {Islam, Sahil and others},
  title        = {{BioPINN}: Biophysics-Informed Neural Network for Epithelial Tissue Fluidization},
  howpublished = {Web application, Indian Institute of Technology Hyderabad},
  version      = {1.0.0},
  year         = {2026},
  url          = {https://thesahilgit.github.io/biopinn/},
}

@article{petridou2019fluidization,
  title={Fluidization-mediated tissue spreading by mitotic cell rounding and non-canonical Wnt signalling},
  author={Petridou, Nicoletta I and Grigolon, Silvia and Salbreux, Guillaume and Hannezo, Edouard and Heisenberg, Carl-Philipp},
  journal={Nature cell biology},
  volume={21},
  number={2},
  pages={169--178},
  year={2019},
  publisher={Nature Publishing Group UK, London}
}

@article{petridou2021rigidity,
  title={Rigidity percolation uncovers a structural basis for embryonic tissue phase transitions},
  author={Petridou, Nicoletta I and Corominas-Murtra, Bernat and Heisenberg, Carl-Philipp and Hannezo, Edouard},
  journal={Cell},
  volume={184},
  number={7},
  pages={1914--1928},
  year={2021},
  publisher={Elsevier}
}

@article{tetley2019tissue,
  title={Tissue fluidity promotes epithelial wound healing},
  author={Tetley, Robert J and Staddon, Michael F and Heller, Davide and Hoppe, Andreas and Banerjee, Shiladitya and Mao, Yanlan},
  journal={Nature physics},
  volume={15},
  number={11},
  pages={1195--1203},
  year={2019},
  publisher={Nature Publishing Group UK, London}
}

@article{atia2018geometric,
  title={Geometric constraints during epithelial jamming},
  author={Atia, Lior and Bi, Dapeng and Sharma, Yasha and Mitchel, Jennifer A and Gweon, Bomi and A. Koehler, Stephan and DeCamp, Stephen J and Lan, Bo and Kim, Jae Hun and Hirsch, Rebecca and others},
  journal={Nature physics},
  volume={14},
  number={6},
  pages={613--620},
  year={2018},
  publisher={Nature Publishing Group UK, London}
}

@article{ilina2020cell,
  title={Cell--cell adhesion and 3D matrix confinement determine jamming transitions in breast cancer invasion},
  author={Ilina, Olga and Gritsenko, Pavlo G and Syga, Simon and Lippoldt, J{\"u}rgen and La Porta, Caterina AM and Chepizhko, Oleksandr and Grosser, Steffen and Vullings, Manon and Bakker, Gert-Jan and Starru{\ss}, J{\"o}rn and others},
  journal={Nature cell biology},
  volume={22},
  number={9},
  pages={1103--1115},
  year={2020},
  publisher={Nature Publishing Group UK, London}
}

@article{grosser2021cell,
  title={Cell and nucleus shape as an indicator of tissue fluidity in carcinoma},
  author={Grosser, Steffen and Lippoldt, J{\"u}rgen and Oswald, Linda and Merkel, Matthias and Sussman, Daniel M and Renner, Fr{\'e}d{\'e}ric and Gottheil, Pablo and Morawetz, Erik W and Fuhs, Thomas and Xie, Xiaofan and others},
  journal={Physical Review X},
  volume={11},
  number={1},
  pages={011033},
  year={2021},
  publisher={APS}
}

@article{zeitlinger1999thorax,
  title={Thorax closure in Drosophila: involvement of Fos and the JNK pathway},
  author={Zeitlinger, Julia and Bohmann, Dirk},
  journal={Development},
  volume={126},
  number={17},
  pages={3947--3956},
  year={1999},
  publisher={The Company of Biologists Ltd}
}

@article{islam2026length,
  title={Length scale of cellular activity determines signatures of epithelial remodeling},
  author={Islam, Sahil and Gupta, Anupam and Rizvi, Mohd Suhail},
  journal={bioRxiv},
  year={2026},
  doi= {10.64898/2026.08.14.744900}
}

@article{sabass2008high,
  title={High resolution traction force microscopy based on experimental and computational advances},
  author={Sabass, Benedikt and Gardel, Margaret L and Waterman, Clare M and Schwarz, Ulrich S},
  journal={Biophysical journal},
  volume={94},
  number={1},
  pages={207--220},
  year={2008},
  publisher={Elsevier}
}

@article{tambe2011collective,
  title={Collective cell guidance by cooperative intercellular forces},
  author={Tambe, Dhananjay T and Corey Hardin, C and Angelini, Thomas E and Rajendran, Kavitha and Park, Chan Young and Serra-Picamal, Xavier and Zhou, Enhua H and Zaman, Muhammad H and Butler, James P and Weitz, David A and others},
  journal={Nature materials},
  volume={10},
  number={6},
  pages={469--475},
  year={2011},
  publisher={Nature Publishing Group UK, London}
}

@article{trepat2009physical,
  title={Physical forces during collective cell migration},
  author={Trepat, Xavier and Wasserman, Michael R and Angelini, Thomas E and Millet, Emil and Weitz, David A and Butler, James P and Fredberg, Jeffrey J},
  journal={Nature physics},
  volume={5},
  number={6},
  pages={426--430},
  year={2009},
  publisher={Nature Publishing Group UK, London}
}

@article{yang2024learning,
  title={Learning dynamics from multicellular graphs with deep neural networks},
  author={Yang, Haiqian and Meyer, Florian and Huang, Shaoxun and Yang, Liu and Lungu, Cristiana and Olayioye, Monilola A and Buehler, Markus J and Guo, Ming},
  journal={arXiv preprint arXiv:2401.12196},
  year={2024}
}

@article{braat2025shape,
  title={Shape matters: inferring the motility of confluent cells from static images},
  author={Braat, Quirine JS and Janzen, Giulia and Jansen, Bas C and Debets, Vincent E and Ciarella, Simone and Janssen, Liesbeth MC},
  journal={Soft Matter},
  volume={21},
  number={33},
  pages={6504--6515},
  year={2025},
  publisher={The Royal Society of Chemistry}
}

@article{athilingam2022proximate,
  title={Proximate larval epidermal cell layer generates forces for Pupal thorax closure in Drosophila},
  author={Athilingam, Thamarailingam and Parihar, Saurabh S and Bhattacharya, Rachita and Rizvi, Mohd S and Kumar, Amit and Sinha, Pradip},
  journal={Genetics},
  volume={221},
  number={1},
  pages={iyac030},
  year={2022},
  publisher={Oxford University Press}
}

\clearpage

\renewcommand{\thefigure}{S\arabic{figure}}
\renewcommand{\thetable}{S\arabic{table}}
\renewcommand{\theequation}{S\arabic{equation}}
\renewcommand{\thepage}{S\arabic{page}}

\setcounter{figure}{0}
\setcounter{table}{0}
\setcounter{equation}{0}
\setcounter{page}{1}

\onecolumngrid
\begin{center}

{\LARGE \textbf{Supplementary Information \\ {\Large for}}}\\[1em]

{\Large \textbf{{\papertitle}
}}\\[1em]

Sahil Islam$^{1}$, Madhurima Majumdar$^{2,3}$, Thamarailingam Athilingam$^{4,5}$,
Anupam Gupta$^{1}$, and Mohd. Suhail Rizvi$^{2,*}$
\\[1em]

{\small
$^{1}$ Department of Physics, Indian Institute of Technology Hyderabad, Telangana, India\\
$^{2}$ Department of Biomedical Engineering, Indian Institute of Technology Hyderabad, Telangana, India\\
$^{3}$ Department of Medical Science and Technology, Indian Institute of Technology Kharagpur, West Bengal, India\\
$^{4}$ Department of Biological Sciences and Bioengineering, Indian Institute of Technology Kanpur, Uttar Pradesh, India\\
$^{5}$ School of Life Sciences, Gibbet Hill Campus, University of Warwick, Coventry, United Kingdom\\[0.5em]
$^{*}$ Corresponding author: suhailr@bme.iith.ac.in
}

\vspace{1em}


\end{center}

\begin{figure}
    \centering
    \includegraphics[width=\linewidth]{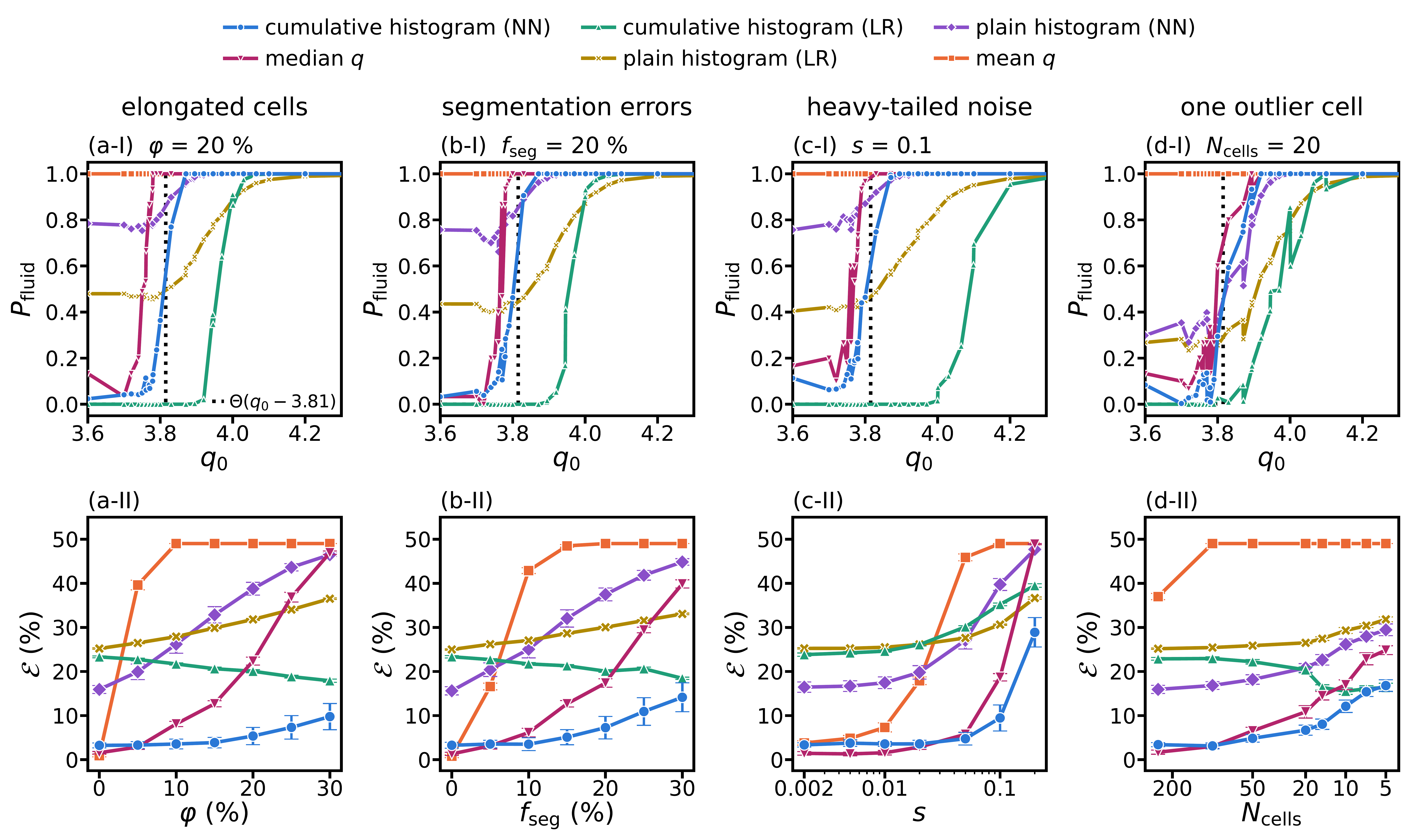}
    \caption{\textbf{Robustness of different classifiers to errors in the measured cell shape index.}
    We add realistic perturbation the cell shape index, $q = \mathrm{perimeter}/\sqrt{\mathrm{area}}$, in simulated test tissues and compare six classifiers.
    Overall, the neural network (NN) trained on the cumulative histogram of $q$ remains the most accurate as the perturbations become stronger.
    To mimic natural cell-to-cell variability, Gaussian noise (standard deviation 0.15) is first added to $q$ of every cell.
    The true tissue state is $\Theta(q_0 - 3.81)$, where $q_0$ is the target shape index of the simulation (black dotted line).
    Classifiers: NN on the cumulative histogram (blue) and on the plain histogram (purple); logistic regression (LR) on the cumulative histogram (green) and on the plain histogram (yellow); and two simple rules that call a tissue fluid-like if the median (magenta) or the mean (orange) of $q$ exceeds $q^* = 3.81$.
    All histograms have 50 bins between $q = 3.5$ and $4.6$.
    Columns show four perturbations:
    (a-\textsf{I},\textsf{II}) Elongated cells: a fraction $\varphi$ of the cells is replaced by randomly selected \textit{Drosophila} notum cells with $q > 4.6$.
    Such cells make up 2--6\,\% of the notum.
    (b-\textsf{I},\textsf{II}) Segmentation errors: a fraction $f_{\rm seg}$ of the cells, chosen at random, is mis-segmented, and their shape index changes as $q \rightarrow q + |z|$ with $z \sim \mathcal{N}(0,1)$.
    (c-\textsf{I},\textsf{II}) Heavy-tailed noise: the shape index of every cell changes as $q \rightarrow q + sC$, where $s$ is the noise strength and $C$ is drawn from the standard Cauchy distribution. Values below $q = 3.545$ --- the shape index of a circle --- are not possible and are redrawn.
    (d-\textsf{I},\textsf{II}) One outlier cell: the shape index of a single cell is set to $q = 20$ in tissues with a decreasing number of cells, $N_{\rm cells}$.
    Tissues in (a--c) have $\approx 256$ cells.
    Row \textsf{I} shows the predicted fluid-like probability, $P_{\rm fluid}$, against $q_0$ at the perturbation strength given above each panel.
    Row \textsf{II} shows the error $\mathcal{E}$ [Eq.~\eqref{eqn:error}] against perturbation strength.
    Each test is repeated 15 times with different training sets and random perturbations; within each repeat, all classifiers are given the same perturbed tissues.
    Row \textsf{I} shows means over repeats and tissues with the same $q_0$; row \textsf{II} shows means $\pm$ SEM over repeats.}
    \label{fig:noise_robustness}
\end{figure}

\begin{figure}
    \centering
    \includegraphics[width=0.5\linewidth]{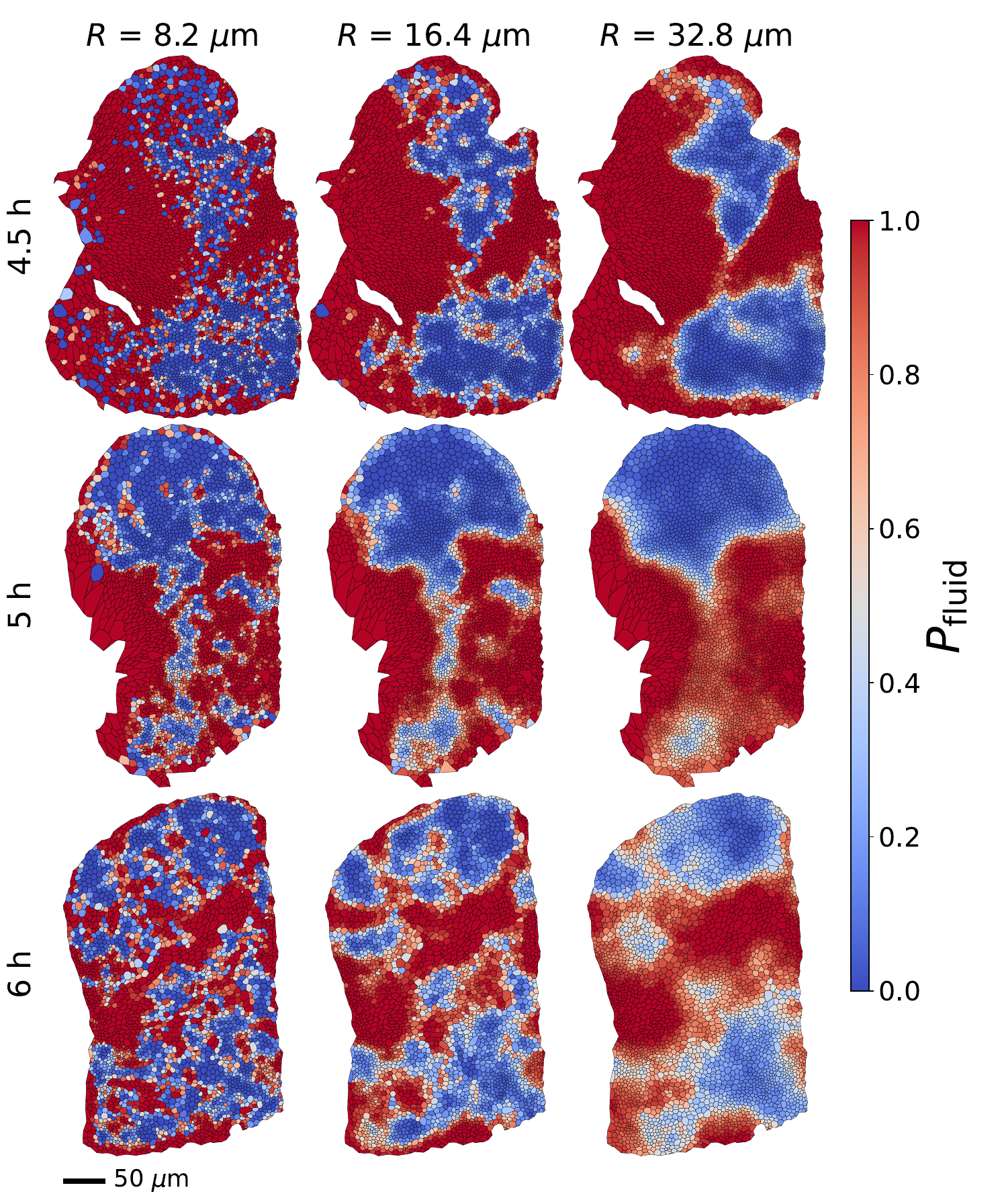}
    \caption{\textbf{Dependence of the Drosophila P(fluid) maps on the neighborhood radius R.}
    Each panel shows P(fluid) for every cell of the right heminotum at 4.5 h, 5 h and 6 h after puparium formation (rows).
    Each cell's prediction comes from the shape factors of all cells whose centers lie within a radius R (= 8.2 $\mu m$), as in Fig.~\ref{fig:drosophila}, and 16.4 and 32.8 $\mu m$ (columns). 
    All maps use the same trained network as Fig.~\ref{fig:drosophila}.
    The large fluid regions keep their position as R increases: at 4.5 h the two fluid domains, at 5 h the fluid band along the medial edge.
    Their boundaries become smoother.
    Small fluid patches, such as the streaks at 6 h, fade as R grows, because each prediction then averages over more surrounding solid-like cells.
    }
    \label{fig:drosophilla_R_dependence}
\end{figure}

\end{document}